\documentclass[10pt,conference]{IEEEtran}

\usepackage{amsmath}
\usepackage{algorithmic}
\usepackage{graphicx}
\usepackage{url}
\usepackage{booktabs}
\usepackage{multirow}
\usepackage{enumitem}
\usepackage{xspace}
\usepackage{microtype}
\usepackage{balance}
\usepackage{xcolor}
\usepackage{makecell}
\usepackage{tcolorbox}
\usepackage{orcidlink}
\hypersetup{hidelinks}

\usepackage{listings}
\usepackage{xcolor}

\definecolor{codegreen}{rgb}{0.13, 0.55, 0.13}
\definecolor{codegray}{rgb}{0.5, 0.5, 0.5}
\definecolor{codepurple}{rgb}{0.58, 0.0, 0.83}
\definecolor{codeblue}{rgb}{0.0, 0.35, 0.75}
\definecolor{backcolour}{rgb}{0.97, 0.97, 0.97}

\lstdefinestyle{pythonstyle}{
    backgroundcolor=\color{backcolour},
    commentstyle=\color{codegreen}\itshape,
    keywordstyle=\color{codeblue}\bfseries,
    numberstyle=\tiny\color{codegray},
    stringstyle=\color{codepurple},
    basicstyle=\ttfamily\footnotesize,%\small,
    breakatwhitespace=false,
    breaklines=true,
    captionpos=b,
    keepspaces=true,
    numbers=left,
    numbersep=8pt,
    showspaces=false,
    showstringspaces=false,
    showtabs=false,
    tabsize=4,
    frame=single,
    framerule=0.4pt,
    rulecolor=\color{codegray},
    xleftmargin=15pt,
    language=Python
}

\title{Can Agentic-based Code Generation Convergence serve as a Correctness Signal?}

\author{
 \IEEEauthorblockN{Aayush Garg}
 \IEEEauthorblockA{
 \textit{Luxembourg Institute of Science}\\\textit{ and Technology (LIST)}\\
 \href{mailto:aayush.garg@list.lu}{aayush.garg@list.lu}
 }
 \and
\IEEEauthorblockN{Jordi Cabot}
\IEEEauthorblockA{
\textit{Luxembourg Institute of Science}\\\textit{ and Technology (LIST)}\\
 \href{mailto:jordi.cabot@list.lu}{jordi.cabot@list.lu}
}
\and
\IEEEauthorblockN{Renzo Degiovanni}
\IEEEauthorblockA{
\textit{Luxembourg Institute of Science}\\\textit{ and Technology (LIST)}\\
 \href{mailto:renzo.degiovanni@list.lu}{renzo.degiovanni@list.lu}
}
}

\begin{document}

\maketitle

\begin{abstract}
LLM-based code generators are stochastic, meaning independent runs on the same input can potentially produce different output. This phenomenon is even more evident in agentic-based code generation, where LLM non-determinism is propagated throughout iterative generations, affecting the agent's autonomous decisions. While running the agent multiple times can help to gain confidence on the LLM's certainty when it converges to the same implementation (self-consistency), it raises the question of whether agreement across runs can serve as a correctness signal. We study this question on SWE-bench Verified (500 real-world GitHub issues) using SWE-agent with nine LLMs spanning three capability tiers (large, mid, and small) with six independent runs per bug, and evaluate patch correctness with augmented test suites. We define convergence as successive runs producing equivalent patches, measured via both semantic (identical test outcomes) and syntactic (identical LLM-generated patches) similarity. Our results show that convergence can serve as a strong indicator for correctness, with its strength as a signal for correctness correlating with LLM capability. For large-tier LLMs, full semantic convergence yields a correctness ratio of up to 76.3\%. This convergence-correctness relationship generalizes to mid-tier and small-tier LLMs, though with lower correctness ratios. For cross-model convergence across 10 within-tier LLM pairs, semantic agreement correlates with correctness, reaching a correctness ratio of 83.6\%. We further analyze how the convergence-correctness relationship varies across bug difficulty levels (Easy, Medium, Hard, and Very Hard). We find that convergence, as a signal for correctness, is the strongest for Easy and Medium difficulty bugs. These findings indicate that convergence can serve as a practical indicator for correctness that complements test-based verification.
\end{abstract}

\section{Introduction}

Recent advances in Large Language Models (LLMs) have changed dramatically how software development tasks are handled. LLMs are used for code completion~\cite{abs-2107-03374, jiang2024surveylargelanguagemodels}, bug finding~\cite{DBLP:journals/pacmpl/LiHZQ24}, program repair~\cite{DBLP:conf/sigsoft/JinSTSLSS23,KhanGGT26}, software testing tasks such as assertion inference~\cite{GargDMCAPT23} and artificial fault injection~\cite{GargDPT24}, and requirements formalization~\cite{NEURIPS2022_d0c6bc64}, among many other tasks. In particular, LLMs are increasingly being integrated into software agents capable of resolving real-world bugs~\cite{JimenezYWYPPN24}. LLMs are by nature stochastic models, meaning independent runs on the same input can produce different outputs~\cite{ZhuLLZLJ024}. Although setting the model temperature to zero can mitigate this issue, it does not guarantee its determinism and can hinder its generation capabilities~\cite{OuyangZHW25}. This phenomenon becomes more evident in agentic-based code generation, where LLM non-determinism is propagated throughout iterative generations, affecting the agent's autonomous decisions. 
Approaches such as self-consistency~\cite{0002WSLCNCZ23} and ensemble strategies~\cite{abs-2503-15838,GargCD26} are built under the assumption that running the LLM multiple times can help to gain confidence in the LLM's output when it converges to the same implementation. 
However, it raises the question:

\textit{Can convergence across runs signal code correctness?}

If an agent produces the same patch across multiple independent runs, or if two different LLMs converge on functionally equivalent patches, is that patch more likely to be correct? Do the results generalize to LLMs of different sizes? 
Understanding under which conditions is beneficial to run the LLM multiple times can enable researchers and practitioners better decision making, mainly in contexts where access to frontier LLMs is limited (due to financial or security related reasons).
Hence, this empirical study investigates the following research questions.

\begin{enumerate}[label=\textbf{RQ\arabic*:}, leftmargin=*]
    \item \textbf{How complementary are multiple runs of the same agent?} 
    We first study the variability of the coding agents, and quantify how the cumulative number of resolved bugs grows across multiple independent runs of the agent with the same model. We study the prevalence of this phenomenon across LLMs of three different tiers (large, mid and small). 

    \item \textbf{Does convergence correlate with correctness?}
    We examine this in two parts across the same three capability tiers (large, mid, and small). 
    Firstly, we examine if \textbf{within-model} convergence correlate with correctness (self-consistency~\cite{0002WSLCNCZ23}). 
    For each model independently, we measure whether bugs where the model produces the same patch across independent runs are more likely to be resolved. 
    
    We measure patch similarity in two ways, \emph{semantically} where the LLM-generated patches have identical test outcomes upon execution, and \emph{syntactically} where the LLMs generate identical patches.

    Secondly, we examine if \textbf{cross-model} agreement correlate with correctness (as in ensemble strategies~\cite{abs-2503-15838}).
    In this case, we measure whether bugs in which two different LLMs produce the same patch (semantically / syntactically) are more likely to be resolved.

    \item \textbf{What are the limits of convergence as a correctness signal?}
    We also examine this in two parts. Firstly, we examine \textit{under which situations convergence does not guarantee correctness}. 
    We characterize the bugs for which the LLMs converge on the same patch across all runs but the patch is not correct, identifying dominant failure patterns.

    Secondly, we examine whether \textit{the convergence-correctness relationship vary by problem difficulty}. 
    We analyze the convergence, as a correctness signal, separately for each difficulty tier in SWE-bench Verified~\cite{JimenezYWYPPN24} dataset (providing Easy, Medium, Hard, Very Hard bug-patching categories) to determine for which types of bugs' convergence is the most predictive.
\end{enumerate}

Our study starts by performing multiple independent runs of the SWE-agent~\cite{YangJWLYNP24} with nine LLMs spanning three capability tiers (large, mid, and small) on the SWE-bench Verified~\cite{JimenezYWYPPN24} dataset. 
Then, we perform a cost-effective analysis to analyze when do N independent agentic runs converge to (semantically/syntactically) the same implementation and determine whether it is correct or incorrect using augmented test suites (N ranges from 2 to 6 runs in our experiments).

Firstly, we find that multiple independent runs of the same LLM are complementary. 
For the large tier, multiple LLMs' runs can improve bug-patching performance in 25.75\% over an average single run of same LLM.
While for the mid and small tiers, the improvement can be significant (73.71\% and 77.06\%, respectively), suggesting that approaches including multiple LLMs' runs might be beneficial only when weaker LLMs are employed. 
%Claude-Opus-4.7 (gpt-5) bug-patching performance improves from 397 (352) patched bugs in an average single run to 450 (441) patched bugs across all six runs, a relative improvement of +13.5\% (+25.2\%). For the mid tier, GPT-4o improves from 160 patched bugs (32.2\%) to 301 patched bugs (60.2\%). For the small tier, Qwen3-32B improves from 121 patched bugs (24.2\%) to 230 patched bugs (46.0\%). 

Secondly, we observe that within-model convergence (i.e. self-consistency) reflects correctness.
For large-tier LLMs, the correctness ratio for semantic convergence increases on average from 66.4\% at N=2 to 77.6\% at N=6. When analyzing syntactic convergence, we observe a similar trend. Although both semantic and syntactic convergence yield a similar level of correctness, semantic convergence is observed more frequently.
We also observe a positive signal for mid-tier and small-tier LLMs, relatively higher than for large-tier LLMs. 
For mid-tier LLMs, semantic convergence obtains a correctness ratio ranging on average from 39.9\% to 50.6\% for N=2..6, an absolute improvement of 10.7\% and a relative improvement of 26.9\%, while syntactic convergence is observed very rarely.
For small-tier LLMs, semantic convergence obtains a correctness ratio ranging on average from 38.0\% to 50.3\% for N=2..6, an absolute improvement of 12.3\% and a relative improvement of 32.4\%, while syntactic convergence is also rare.
Despite the lower correctness ratios for mid-tier and small-tier LLMs, the convergence-correctness relationship holds across all nine LLMs and its relative improvements are more significant than for large-tier LLMs. 

Thirdly, we study cross-model convergence across 10 within-tier LLM pairs. The pairs frequently produced semantically similar implementations, for which we study the cross-model convergence. Cross-model syntactic convergence is rare across all pairs.
For the large-tier pair (GPT-5 vs Claude-Opus-4.7), the correctness ratio at full semantic convergence (6/6) reaches 83.6\%.
Mid-tier pairs achieve correctness ratios ranging from 50.0\% to 76.1\% at full semantic convergence.
Small-tier pairs range from 62.1\% to 72.8\%.

Fourthly, we analyze how convergence varies across bug difficulty levels (Easy, Medium, Hard, and Very Hard). We find that convergence, as a signal for correctness, is the strongest for Easy and Medium difficulty bugs. For instance, large-tier LLMs at full (6/6) semantic convergence achieve a correctness ratio of 82.4\% for Easy bugs and 63.0\% for Medium bugs, compared to single-run baselines of 78.6\% and 59.0\%. Mid-tier and small-tier LLMs show the same pattern, with correctness ratios of 60.7\% and 55.7\% for Easy bugs at full semantic convergence, compared to baselines of 51.4\% and 44.3\%. For Hard and Very Hard bugs, convergence is rare across all tiers and sample sizes are too small for reliable analysis. For Easy and Medium bugs, which account for 90.8\% of the dataset, full semantic convergence consistently exceeds the single-run baseline across all tiers.

Fifthly, we find that convergence does not guarantee correctness. Even when all 6 runs of an LLM converge to the same patch, the patch can still be incorrect. On average, 30.4\% of fully semantically converged bugs are incorrect for large-tier LLMs, compared to 56.0\% for mid-tier and 57.7\% for small-tier LLMs. Full syntactic convergence at $6/6$ is rare outside the large tier, though at lower convergence levels ($N = 2/6$) all 9 LLMs show syntactic convergence with correctness ratios ranging from 46.4\% to 80.6\%. Among the incorrect converged bugs, the majority are incomplete fixes (55.2\% on average per LLM), where the patch addresses only a subset of required test cases.

With this study, we make the following contributions.
\begin{itemize}[leftmargin=*]
    \item Concrete evidence of agents' per-run complementarity, where multiple runs of the same LLM resolve more bugs than any single run, although it might be useful only when weaker LLMs are used. 
    \item A systematic correlation analysis demonstrating that within-model convergence and cross-model agreement can serve as correctness signals on SWE-bench Verified, with correctness assessed on augmented test suites.
    %, with quantified precision across convergence levels, patch-similarity methods, and models.
    \item A detailed characterization of when convergence does not guarantee correctness, identifying incomplete fixes as the dominant failure pattern, and showing that convergence, as a signal for correctness, varies by bug difficulty.
    % \item \rev{[NOT SURE IF STILL HOLDS: REVISE AFTER FINISHING RQ3 | Aayush: Moved to discussion] A convergence-based early stopping strategy that reduces computational cost by 10-24\% at 86-91\% precision, a +19-23\% increase over naive fixed-$k$ and random baselines.}
    % \item \rev{[NOT SURE IF STILL HOLDS: REVISE AFTER FINISHING RQ3]A structured decision framework for practitioners that maps model capability and bug difficulty to recommended convergence thresholds, with explicit precision estimates at each decision point.}
\end{itemize}

\section{Background and Related Work}

Our work resides at the intersection of LLM-based software engineering agents, self-consistency and ensemble methods, and uncertainty quantification for code generation.

\textbf{LLM-based Software Engineering Agents.}
Jimenez et al.~\cite{JimenezYWYPPN24} introduced SWE-bench, a benchmark of 2,294 real-world GitHub issues across 12 Python repositories, where LLMs must generate patches that pass the project's test suite. The landscape of LLM-based SE agents has since diversified. GitHub Copilot~\cite{abs-2107-03374}, built on OpenAI's Codex model, brought AI-assisted coding to developers as an IDE-integrated pair programmer. Code Llama~\cite{abs-2308-12950} provided open-weight foundation models for code, enabling broader research access. Recent work by Hassan et al.~\cite{HassanLRGC00TOL24} argues for a shift from such task-driven copilots toward goal-driven AI pair programmers that are SE-aware and self-learning. Anthropic's Claude Code~\cite{Anthropic25} brings reasoning capabilities directly into the terminal, enabling autonomous code editing, debugging, and repository navigation. OpenHands~\cite{0001LSXTZPSLSTL25} (formerly OpenDevin) provides an open, extensible platform for AI-assisted software developers as generalist agents. Aider~\cite{Gauthier24} offers AI pair programming in the terminal with git integration, while Devin~\cite{Devin24}, announced by Cognition AI, was described as the first AI software engineer capable of autonomously handling full engineering tasks end-to-end. These agents differ in architecture (IDE-integrated vs terminal-based vs generalist), autonomy level (copilot vs autonomous agent), and reasoning capability, yet all share a common property of stochasticity. Empirical studies confirm that LLM-based code generators exhibit non-determinism across repeated runs~\cite{OuyangZHW25}, with 47-76\% of tasks producing different outputs under default settings. This variation in agent design and the pervasive stochasticity of their outputs motivate our investigation into whether convergence behavior, and its value as a correctness signal, is consistent across models or architecture-dependent.

Specialized architectures have also emerged. Yang et al.~\cite{YangJWLYNP24} proposed SWE-agent, which provides language model agents with a custom agent-computer interface for navigating repositories, editing code, and executing tests. More recently, Gao et al.~\cite{abs-2507-23370} introduced Trae Agent, an agent-based ensemble reasoning approach that achieved state-of-the-art results on SWE-bench leaderboard at the time of its release. Xia et al.~\cite{XiaDDZ25} provided a systematic taxonomy of LLM-based SE agents, identifying key design dimensions such as planning strategy, tool use, and multi-agent coordination. These agents are inherently stochastic, meaning independent runs on the same issue frequently produce different patches, motivating the need for correctness signals beyond single-run evaluation.

We conduct our study on \textbf{SWE-bench Verified}~\cite{JimenezYWYPPN24}, a curated subset of 500 instances from the SWE-bench dataset, verified by human annotators to be solvable and well-specified. This subset has become the standard benchmark for evaluating LLM-based SE agents. The human verification is critical for convergence studies. When a model converges on an incorrect patch, we need confidence that the task was genuinely solvable rather than ill-specified, ensuring that cases where convergence produces an incorrect patch reflect model limitations rather than benchmark noise. Nevertheless, the test suites of SWE-bench can be non-exhaustive and accept overfitted patches~\cite{WangPL2026,AhmedGSH2026}, which has motivated test augmentation approaches. In this study, we use the augmented test suites from SWE-ABS~\cite{abs-2603-00520}, which strengthen the original tests through program slicing and mutation-driven adversarial patches.

\textbf{Self-Consistency in Language Models.}
The closest conceptual prior to our work is self-consistency prompting~\cite{0002WSLCNCZ23}, which samples multiple reasoning paths and selects the most consistent answer. Self-consistency improved performance across arithmetic and commonsense reasoning benchmarks, and was later generalized to universal self-consistency~\cite{abs-2311-17311}. Our work studies convergence in the agentic setting, where each run is an autonomous multi-step trajectory in which the agent navigates a repository, reads files, edits code, and runs tests, often spanning dozens of tool calls where non-determinism compounds at every decision point. Convergence in this context reflects agreement of an entire problem-solving process rather than agreement among sampled outputs from a single prompt. Additionally, in software engineering multiple correct patches may exist for the same bug, so the question shifts from ``which answer is most popular'' to ``does convergence at any level predict correctness''. We study convergence as a correctness signal across nine LLMs spanning three capability tiers, and systematically characterize when it fails to guarantee correctness.

\textbf{Ensemble and Voting Methods for Code Generation.}
Combining multiple models to improve SE outcomes has a long history, from defect prediction~\cite{ZhangLWH23,GargDJCPT22,RidoySCA24} to patching~\cite{KhanGT25,GargKDT26}. In the LLM era, ensemble approaches generate multiple candidates and select via voting or reranking~\cite{abs-2503-15838}. However, naive consensus voting can fall into a ``popularity trap'', amplifying common but incorrect outputs rather than identifying the correct one~\cite{abs-2510-21513}. Our work differs from both traditional ensembles and self-consistency. We do not aim to \textit{select} the best patch, but rather study whether the \textit{degree of convergence} itself serves as a correctness indicator. For a practitioner running an agent multiple times, the question is not just ``which patch to pick'' but ``should I trust this result at all'', a question about calibration rather than selection.

\textbf{Agreement and Convergence in Software Engineering.}
The idea that agreement signals correctness has deep roots in software engineering. N-version programming~\cite{532621} uses independently developed versions and accepts outputs on which multiple versions agree. However, in that setting the versions are developed by independent teams, whereas our ``versions'' are samples from the same model, raising the question of whether agreement among independent runs of the same model carries the same signal. In code review, inter-reviewer agreement is a well-established quality signal~\cite{McIntoshKAH14}, but this involves human judgment rather than automated, repeatable evaluation. More recently, patch diversity has been studied as a quality indicator in automated program repair~\cite{GouesNFW12,LiuK0B19}, where low diversity in generated patches correlates with incorrect fixes. However, that work studies diversity of candidate patches from a \textit{single run}, whereas we study convergence/agreement across \textit{independent runs}, a distinction that matters because single-run diversity reflects the model's internal search, while cross-run agreement reflects whether the model consistently arrives at the same solution when starting from scratch.

\textbf{Uncertainty Quantification for Code Generation.}
A growing body of work addresses uncertainty estimation for LLM-generated code. Semantic entropy has been proposed as a hallucination detection method for LLMs~\cite{FarquharKKG24}, and more recently, Xu et al.~\cite{abs-2605-12201} proposed methods using semantic entropy and functional correctness predictors to estimate confidence in generated patches. Sharma and David~\cite{abs-2502-11620} showed that standard natural language uncertainty measures fail to correlate with correctness in code generation, but that symbolic clustering via symbolic execution enables statistically significant correlation. This finding motivates the exploration of behavioral signals, such as convergence, as an alternative to token-level uncertainty. Our contribution complements this line of work by providing an empirical characterization of when convergence, a signal that requires no additional model or training, correlates with correctness, and when it fails. This is particularly relevant in settings where test execution is expensive, not always available, or the test suite may be incomplete.

Several recent works have studied agreement across LLM outputs as a quality signal for code generation. Mahmud et al.~\cite{abs-2503-15838} use similarity-based voting across ensemble LLMs to select patches, and Vallecillos Ruiz et al.~\cite{abs-2510-21513} study consensus strategies for code generation and repair, finding that naive agreement can amplify common errors and coined the term the ``popularity trap''. Self-consistency has also been applied to code generation~\cite{ZhaoTFCW25,ZhaoQLZLS25}, using majority agreement to select among candidate outputs. Our work differs from these efforts in several ways. 
First, we study convergence as a \textit{continuous diagnostic signal} rather than a binary selection mechanism, characterizing the full gradient from minimal (2 runs) to full (N runs, 6 in our experiments) convergence. 
Second, we systematically characterize \textit{when convergence does not guarantee correctness}, identifying patterns where converged patches are still incorrect that prior work does not address. Third, we study \textit{within-model} convergence across independent runs, complementing the cross-model ensemble focus of prior work. 
% \rev{[REVISE, MOVED TO DISCUSSION] Fourth, we demonstrate convergence-based \textit{early stopping}, a practical application not explored in prior ensemble studies.
% }

\section{Methodology}
\label{sec:methodology}

We define \textit{convergence} as the degree to which an LLM-based agent produces the same output across independent runs on the same bug. We study convergence both within a single model (multiple runs) and across different models, using two complementary similarity methods.

\subsection{Similarity Methods}
\label{sec:similarity}

We use two complementary methods to determine whether two patches are equivalent, namely syntactic and semantic similarity, a distinction also drawn in earlier works~\cite{OjdanicGKDP23,OjdanicKGDPT23,GargODCPT23}.

\textbf{Syntactic Similarity.}
We preprocess both patches by stripping whitespace and collapsing blank lines, then normalize variable names by replacing single-character identifiers and suffixed names (e.g., \texttt{var1}, \texttt{tmp\_0}) with the placeholder \texttt{\_VAR\_}. Two patches are considered equivalent if their normalized text matches exactly. This captures whether the model produces the same code structure, up to trivial naming choices.

To conduct \textit{Normalization validation}, we manually inspected a random sample of 100 patch pairs (50 classified as matching, 50 as non-matching by the syntactic method). All 50 matched pairs were genuinely equivalent (no false positives). 48 of 50 non-matched pairs were genuinely different (2 false negatives where normalization collapsed semantically distinct identifiers).

\textbf{Semantic Similarity.}
Using the SWE-bench evaluation report for each patch, we extract the full set of test outcomes, i.e., which tests transitioned from fail to pass (\texttt{FAIL\_TO\_PASS}) and which previously passing tests still pass (\texttt{PASS\_TO\_PASS}). Two patches are semantically equivalent if they produce identical test outcome sets, capturing functional equivalence even when code differs.

Syntactic convergence measures \textit{how} the model solves the problem (same code). Semantic convergence measures \textit{what} it achieves (same test outcomes). A bug may show semantic convergence without syntactic convergence when the model finds different code that passes the same tests.

\subsection{Correctness Ratio}

SWE-bench~\cite{JimenezYWYPPN24} provides an automatic way to check whether a generated patch is correct (resolved) or not, i.e., it has to pass the fail-to-pass and pass-to-pass tests.

When we consider multiple agentic executions, we compute the \emph{ratio} of the generated patches that are marked as resolved by SWE-bench. 
Without losing generalization, when we have pairs of executions (i.e., $n = 2$), the \emph{correctness ratio} can be: 0\% if both patches are incorrect (patch judged as unresolved); 50\% if just one of the patches was deemed correct by SWE-bench; and 100\% if both patches were found correct. 
The average of all the execution pairs will tell us how likely the agent is to produce a correct patch, when 2 agentic executions are performed. 
The same idea can be generalized to any $n$, formalized as follows.

Let $\mathcal{I}$ be the set of evaluated issues (500 in total, from SWE-bench Verified), $N$ the total number of agentic executions performed per issue, and $n \in \{2, 3, \dots, N\}$ the subset size
considered in the cost-effectiveness analysis.
Let $\binom{[N]}{n}$ denote the
collection of all $\binom{N}{n}$ subsets of size $n$ drawn from the $N$ executions,
and for a given subset $\mathcal{S} \in \binom{[N]}{n}$ and issue $i \in \mathcal{I}$,
let $r_i^{(\mathcal{S})} \in \{0, 1, \dots, n\}$ be the number of patches in
$\mathcal{S}$ marked as \emph{resolved} by SWE-bench.

The \emph{correctness ratio} for issue $i$ at subset size $n$ is defined as the
average over all $\binom{N}{n}$ subsets:

\begin{equation}
    CR_i^{(n)} = \frac{1}{\binom{N}{n}}
    \sum_{\mathcal{S} \,\in\, \binom{[N]}{n}}
    \frac{r_i^{(\mathcal{S})}}{n}
    \label{eq:correctness_ratio}
\end{equation}

\noindent and the \emph{average correctness ratio} over all evaluated issues
at subset size $n$ is:

\begin{equation}
    \overline{CR}^{(n)} = \frac{1}{|\mathcal{I}|}
    \sum_{i \,\in\, \mathcal{I}} CR_i^{(n)}, \qquad n \in \{2, 3, \dots, N\}
    \label{eq:avg_correctness_ratio}
\end{equation}

% \noindent where $CR_i^{(n)} \in [0.0\%, 100.0\%]$, with boundary cases
% $CR_i^{(n)} = 0.0\%$ when $r_i^{(n)} = 0$ (no correct patch generated) and $CR_i^{(n)} = 100.0\%$
% when $r_i^{(n)} = n$ (all generated patches are correct).

\subsection{Convergent Executions}

Although the previous definition applies to any subset of $n$ agentic executions, we are interested in distinguishing convergent from non-convergent executions. 

Let $\mathcal{P}_i^{(n)} = \{p_i^{(1)}, p_i^{(2)}, \dots, p_i^{(n)}\}$ be the set of
patches generated by $n$ agentic executions for issue $i \in \mathcal{I}$, and let
$\text{sim}(p, q) \in \{0, 1\}$ be a similarity metric that determines whether two
patches are equivalent (i.e., semantically or syntactically the same).

A subset of $n$ executions for issue $i$ is said to be \emph{fully convergent} if
all pairwise patches are equivalent:

\begin{equation}
    \text{conv}(\mathcal{P}_i^{(n)}) =
    \begin{cases}
        1 & \text{if } \forall\, p, q \in \mathcal{P}_i^{(n)},\ \text{sim}(p, q) = 1 \\
        0 & \text{otherwise}
    \end{cases}
    \label{eq:convergence}
\end{equation}

\subsection{Cross-Model Agreement}

Let $(m_a, m_b)$ be a pair of LLMs from the same capability tier. For each model
$m \in \{m_a, m_b\}$ and issue $i \in \mathcal{I}$, let
$\mathcal{P}_i^{(m, n)} = \{p_i^{(m,1)}, p_i^{(m,2)}, \dots, p_i^{(m,n)}\}$
be the set of $n$ patches produced by model $m$.
The \emph{cross-model patch set} for issue $i$, pooling all $2n$ executions
across both LLMs, is:

\begin{equation}
    \mathcal{P}_i^{\times(n)} = \mathcal{P}_i^{(m_a, n)}
    \cup\, \mathcal{P}_i^{(m_b, n)}
    \label{eq:cross_model_patch_set}
\end{equation}

\noindent The two LLMs are said to \emph{converge} on issue $i$ at subset
size $n$ if and only if all $2n$ patches are pairwise equivalent:

\begin{equation}
    \text{conv}(\mathcal{P}_i^{\times(n)}) =
    \begin{cases}
        1 & \text{if } \forall\, p, q \in \mathcal{P}_i^{\times(n)},\
                \text{sim}(p, q) = 1 \\
        0 & \text{otherwise}
    \end{cases}
    \label{eq:cross_model_convergence}
\end{equation}

% For cross-model analysis, we compare GPT-5 mini and Claude Opus 4.7 using a \textit{set-based} comparison as the run indices are arbitrary (runs are unordered and independent). The comparison is directional, meaning one model serves as the \textit{query} side and the other as the \textit{target} set. For each query run, we ask whether a matching patch exists in the target model's output set. We use GPT-5 mini as the query and Claude Opus 4.7 as the target, testing the practical scenario of a practitioner using a faster model and checking whether a more capable model independently arrived at the same solution. We,
% \begin{enumerate}
%     \item Collect all patches produced by each model across its 6 runs for a given bug.
%     \item For each GPT-5 mini run, check whether \textit{any} Claude Opus 4.7 run produced a matching patch. The agreement score is the fraction of GPT-5 mini runs with at least one match.
% \end{enumerate}
% This yields buckets from 1/6 to 6/6, where 6/6 means every GPT-5 mini run found a matching patch in Claude Opus 4.7's output set. We discuss this directional choice as a threat to validity (Section~\ref{sec:threats}).

\subsection{Reference run as baseline}

%\textbf{Number of runs.} 
We perform six runs ($N=6$) of the SWE-agent with each of the 9 LLMs to provide sufficient convergence levels while keeping computational cost manageable.
This number of runs provides fine-grained convergence buckets (6 runs $\times$ 500 bugs $\times$ 9 LLMs). To validate this choice, we confirmed whether the convergence-correctness correlation is stable across $N=3..6$. Full syntactic convergence is rare for mid-tier and small-tier LLMs (1--5 bugs per LLM), so we report this validation for Claude-Opus-4.7 (large tier), which has 136--154 syntactically converged bugs across $N=3..6$. The full-convergence correctness ratio is 87.0\% for $N=3$, 86.8\% for $N=4$, 87.0\% for $N=5$, and 86.0\% for $N=6$, confirming that the results are not dependent on the specific $N=6$ choice. To assess the improvement of the multiple convergent agentic runs, we use the \emph{average correctness ratio} of the $6$ runs, i.e. $\overline{CR}^{(6)}$, as the reference execution.

% {We use the median run ($\textit{median}(r_1,\ldots,r_N)$) as the convergence reference. This choice is principled for three reasons. (1) Using a fixed, deterministic reference means any researcher with the same run ordering can replicate the analysis without ambiguity. (2) Selecting the best-performing run as reference would artificially inflate convergence scores, since higher-quality patches are more likely to match. (3) Run~1 was the first run completed for each model and was not selected post hoc.
% }

% \rev{[RENZO: If we take the mean/median run as reference, this is not needed.]
% \textbf{Reference run ablation.} To assess sensitivity to the reference run choice, we recomputed convergence using four reference strategies, namely first run, last run, best-performing run, and worst-performing run (Section~\ref{sec:reference-ablation}). We find that the 6/6 precision is consistent across all strategies, confirming that our results are not driven by a particular reference choice.
% }

\subsection{Statistical Analysis}

We report the correctness ratio (resolved / total) for each convergence bucket with Wilson 95\% confidence intervals (CIs)~\cite{Wilson1927ProbableIT}, which provide better coverage than Wald intervals for small samples and extreme proportions. All statistics are reported per-model.

\section{Experimental Setup}

\subsection{Models and Agent Scaffolding}

All LLMs are evaluated through the SWE-agent framework~\cite{YangJWLYNP24}, which provides a standardized agent-computer interface for navigating repositories, editing code, and executing tests. Using the same scaffolding for all LLMs ensures that convergence differences reflect LLM properties rather than agent architecture choices.

\textbf{SWE-agent} uses a Docker-based execution environment (Python 3.11) with a 180-second startup timeout. The system prompt instructs the agent to (1) explore relevant code, (2) create a reproduction script, (3) edit source files, (4) verify the fix, and (5) consider edge cases. The agent has access to bash, file editing, and code execution tools. Each instance is allocated up to 50 model calls and a 100,000-character observation limit.

We study \textbf{9 LLMs} from five providers, grouped into three capability tiers based on parameter count and provider positioning. Each LLM was run 6 times. This selection spans closed-source and open-weight LLMs, enabling us to study whether convergence behavior varies across capability levels.

\textit{Large tier:}
\begin{enumerate}
\item \textbf{GPT-5}, OpenAI's flagship reasoning model (released August 2025), with a 400K-token context window and configurable reasoning effort~\cite{abs-2601-03267}.
\item \textbf{Claude-Opus-4.7}, Anthropic's flagship reasoning model (released April 2026), with a 1M-token context window and adaptive extended thinking that allocates more compute to harder problems~\cite{anthropic_opus47_2026}.
\end{enumerate}

\textit{Mid tier:}
\begin{enumerate}[resume]
\item \textbf{Claude-Sonnet-4}, Anthropic's hybrid reasoning model (released May 2025), with a 200K-token context window and extended thinking for deeper reasoning~\cite{anthropic_sonnet4_2025}.
\item \textbf{GPT-4o}, OpenAI's multimodal model (released May 2024), with a 128K-token context window~\cite{openai_gpt4o_2024}.
\item \textbf{Claude-Sonnet-3.5}, Anthropic's mid-range model (released June 2024), with 200K-token context window~\cite{anthropic_sonnet35_2024}.
\item \textbf{Devstral-2-123B}, Mistral AI's open-weight coding model (released December 2025), a 123B-parameter dense transformer with a 256K-token context window~\cite{mistralai_devstral2_2025}.
\end{enumerate}

\textit{Small tier:}
\begin{enumerate}[resume]
\item \textbf{Kimi-K2-Instruct}, Moonshot AI's open-weight model (released July 2025), a mixture-of-experts architecture with 1T total parameters and 32B active, with a 200K-token context window~\cite{abs-2507-20534}.
\item \textbf{Qwen3-32B}, Alibaba's open-weight model (released April 2025), a 32B-parameter dense model with a 128K-token context window and hybrid thinking modes~\cite{qwenteam_qwen3_2025}.
\item \textbf{GPT-5-mini}, OpenAI's lightweight cost-efficient model (released August 2025), with a 400K-token context window and configurable reasoning effort for balancing speed and depth~\cite{abs-2601-03267}.
\end{enumerate}

All runs used temperature $t = 1.0$ and default top-$p$ sampling~\cite{ZhuLLZLJ024}, ensuring meaningful stochasticity across runs.

\subsection{Benchmark}

We use SWE-bench Verified, a curated subset of 500 instances from SWE-bench~\cite{JimenezYWYPPN24}. Each instance corresponds to a real GitHub issue paired with a gold patch and test suite. An instance is resolved if the LLM's patch passes all previously failing tests (\texttt{FAIL\_TO\_PASS}) while maintaining all previously passing tests (\texttt{PASS\_TO\_PASS}).

\begin{figure*}[t]
    \centering
    \includegraphics[width=\textwidth]{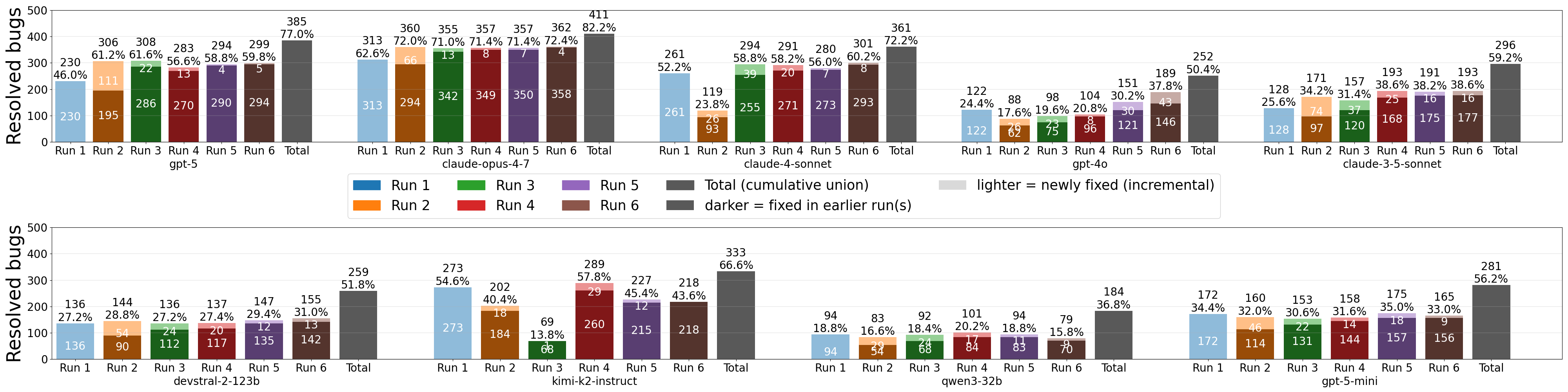}
    \vspace{-2em}
    \caption{Per-run complementarity. Each bar shows newly resolved (light) and previously resolved (dark) bugs. On average, cumulative union increased by 25.75\% for large-tier LLMs, 73.71\% for mid-tier LLMs, and 77.06\% for small-tier LLMs after 6 runs.}
    \vspace{-1.5em}
    \label{fig:complementarity}
\end{figure*}

Semantic convergence is defined over test outcomes, so judging correctness with the same tests would make the two measures dependent, i.e., two patches with identical outcomes on the original tests would necessarily receive the same correctness verdict. Moreover, the original test suites may be non-exhaustive and accept incorrect patches~\cite{WangPL2026,AhmedGSH2026}. To avoid both threats, we decouple the two measures. Convergence is computed from the original runs, while the correctness of every patch is determined independently with SWE-ABS~\cite{abs-2603-00520}, an augmented version of the SWE-bench Verified test suites. SWE-ABS strengthens the tests of all 500 instances through program slicing and mutation-driven adversarial patches, and a patch is considered correct (resolved) only if it passes these strengthened tests. As a result, two patches that are semantically equivalent under the original tests can still differ in correctness, which allows us to assess whether convergence indicates correctness beyond the original test suite.

Each instance is labeled with an official difficulty tier, namely \textit{Easy} ($<$15 min, $\approx$194 instances), \textit{Medium} (15 min-1 hour, $\approx$260), \textit{Hard} (1-4 hours, $\approx$42), and \textit{Very Hard} ($>$4 hours, 3 instances).

\subsection{Data and Infrastructure}

All 500 bugs were submitted in every run. For each run, we extract the LLM's proposed patch (\texttt{patch.diff}) and evaluation report (\texttt{report.json}) per bug. The report contains the \texttt{resolved} flag and test outcomes (\texttt{FAIL\_TO\_PASS} and \texttt{PASS\_TO\_PASS} sets) used for semantic similarity.

Patches are \textbf{extracted} as the full \texttt{patch.diff} output from the SWE-bench evaluation harness. Our syntactic normalization (Section~\ref{sec:similarity}) preprocesses patches by stripping per-line whitespace, collapsing multiple blank lines, and normalizing variable names.

Each run submits all 500 bugs and takes 2--8 hours of wall-clock time depending on the LLM. API costs per million tokens at the time of our runs were \$1.25/\$10.00 (input/output) for GPT-5 and \$5.00/\$25.00 for Claude-Opus-4.7 in the large tier, \$3.00/\$15.00 for Claude-Sonnet-4 and Claude-Sonnet-3.5 and \$5.00/\$20.00 for GPT-4o in the mid tier, and \$0.25/\$2.00 for GPT-5-mini in the small tier. A single run costs approximately \$70--200 for large-tier LLMs, \$105--140 for closed-source mid-tier LLMs, and \$15--25 for small-tier LLMs. The open-source LLMs (Devstral-2-123B, Kimi-K2-Instruct, Qwen3-32B) were self-hosted on NVIDIA H100 GPUs at no additional API cost. Convergence analysis (post-processing) takes under 2 minutes on a laptop with an Intel Core i7-1265U CPU and 32 GB RAM.

\section{Results}

\subsection{RQ1: Variability and Complementarity Across Runs}
\label{sec:rq1}

\begin{table}[t]
\centering
\caption{Variability and complementarity of resolved bugs across six runs per LLM. Mean, standard deviation (SD) and coefficient of variation (CV) are over the six runs. Union is the bug count resolved by at least one run, and Gain is Union minus Mean.}
\vspace{-1em}
\label{tab:variability_complementarity}
\resizebox{\linewidth}{!}{
\begin{tabular}{lrrrr|rrrr}
\toprule
& \multicolumn{4}{c}{Runs variability} & \multicolumn{4}{c}{Runs Complementarity} \\
\cmidrule(lr){2-5} \cmidrule(lr){6-9}
LLM & \multicolumn{2}{c}{Mean (\%)} & SD & CV (\%) &  \multicolumn{2}{c}{Union (\%)} & \multicolumn{2}{c}{Gain vs.\ mean (\%) } \\
\midrule
GPT-5             & 287 & 57.3 &  29 & 10.18 & 385 & 77.0 &  +98 &  +34.3 \\
Claude-Opus-4.7   & 351 & 70.1 &  19 &  5.31 & 411 & 82.2 &  +60 &  +17.2 \\
Claude-Sonnet-4   & 258 & 51.5 &  69 & 26.91 & 361 & 72.2 & +103 &  +40.1 \\
GPT-4o            & 125 & 25.1 &  38 & 30.53 & 252 & 50.4 & +127 & +101.1 \\
Claude-Sonnet-3.5 & 172 & 34.4 &  26 & 15.16 & 296 & 59.2 & +124 &  +71.9 \\
Devstral-2-123B   & 142 & 28.5 &   8 &  5.38 & 259 & 51.8 & +116 &  +81.8 \\
Kimi-K2-Instruct  & 213 & 42.6 &  78 & 36.64 & 333 & 66.6 & +120 &  +56.3 \\
Qwen3-32B         &  90 & 18.1 &   8 &  8.92 & 184 & 36.8 &  +94 & +103.3 \\
GPT-5-mini        & 164 & 32.8 &   8 &  5.17 & 281 & 56.2 & +117 &  +71.5 \\
\bottomrule
\end{tabular}
}
\vspace{-1.5em}
\end{table}

For each LLM, \textbf{Figure~\ref{fig:complementarity}} shows the total number of bugs solved in each run, and Table~\ref{tab:variability_complementarity} summarizes the mean, standard deviation (SD) and coefficient of variation (CV) in the six runs. 
On average, Claude-Opus-4.7 resolves 351 bugs (70.1\%) and is one of the most stable LLMs (CV of 5.31\%) in terms of bugs resolution.
Some smaller models also seem stable, e.g. Devstral-2-123B (CV 5.38\%), GPT-5-mini (5.17\%) and Qwen3-32B (8.92\%), but their performance is poor in comparison with large LLMs, with only 28.5\%, 32.8\%, and 18.1\% of bugs resolved, on average.
The rest of Mid/small-tier LLMs show a high SD and CV, e.g. GPT-4o (CV of 30.53\%) and Kimi-K2-Instruct (CV of 36.64\%), evidencing a high run to run variability across the different runs.

We now go one step further and analyse the complementarity between the runs (i.e. whether the same or different bugs are resolved run by run), irrespective of the variability in the total number of bugs resolved. \textbf{Table~\ref{tab:variability_complementarity}} show that multiple runs resolve substantially more bugs than any single run, proving concrete evidence of runs complementarity. 
Among the \textbf{large-tier} LLMs, GPT-5 resolves 287 bugs on average (57.3\%) and reaches 77.0\% (385/500) after 6 runs, an increase of 34.3\% from the mean. Claude-Opus-4.7 resolves 351 bugs on average (70.1\%) and reaches 82.2\% (411/500) after 6 runs (+17.2\% w.r.t. mean). On average, the cumulative union of large-tier LLMs increases by 25.75\% in the 6 runs (Gain vs mean in Table~\ref{tab:variability_complementarity}).

Among the \textbf{mid-tier} LLMs, Claude-Sonnet-4 resolves 51.5\% of the bugs on average (258/500) and reaches 72.2\% (361/500) after 6 runs, an increase of 40.1\% w.r.t. the mean. GPT-4o resolves just 25.1\% bugs on average (125/500) and reaches 252/500 (50.4\%), a significant +101.1\% of improvement w.r.t. the mean. Claude-Sonnet-3.5 goes from 172 (bugs resolved on average) to 296 (across the cumulative union), a +71.9\% w.r.t the mean. Devstral-2-123B resolves 142 bugs (28.5\%) on average, and reaches 259 bugs solved across the 6 runs, an improvement of 81.8\%. On average, the cumulative union of mid-tier LLMs increases by 73.71\% in the 6 runs.

\begin{figure*}[t]
    \centering
    \includegraphics[width=\textwidth]{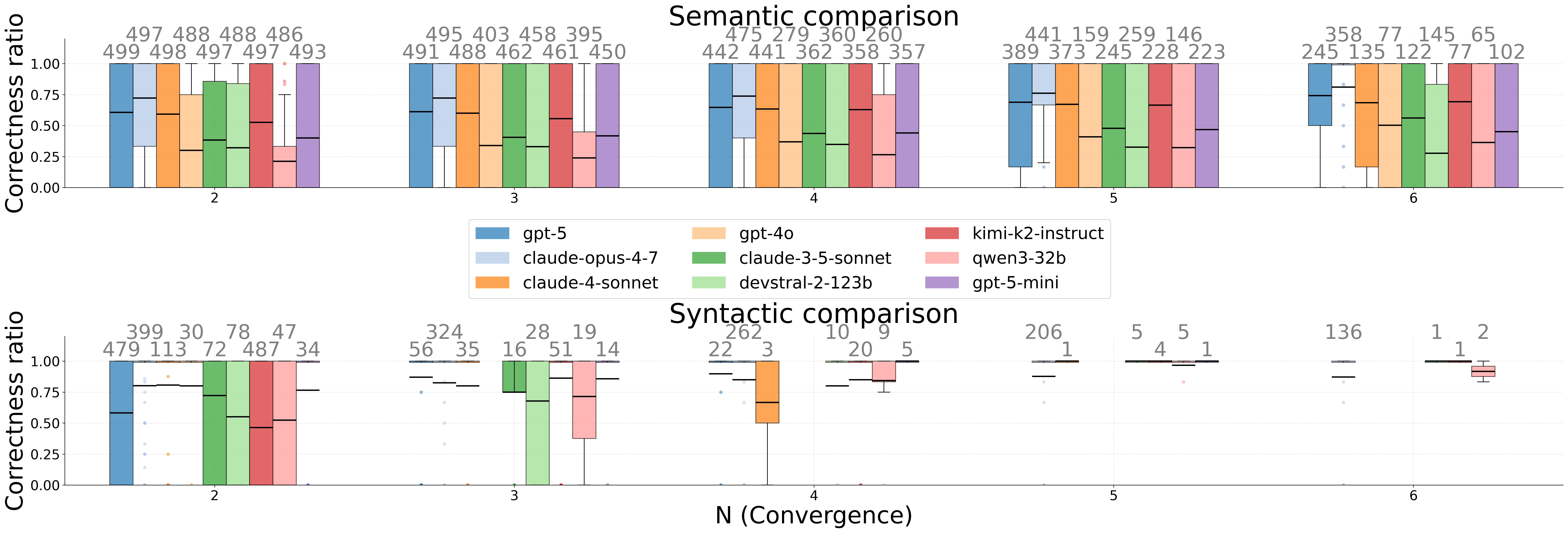}
    \vspace{-2em}
    \caption{Within-model semantic and syntactic convergence across 6 runs for all 9 LLMs. Converged bug count is represented above each bar in grey.}%Stacked bars show resolved (dark) and unresolved (light) bugs out of 500.}
    \label{fig:convergence}
    \vspace{-1.1em}
\end{figure*}

Among the \textbf{small-tier} LLMs, Kimi-K2-Instruct resolves 213 bugs on average (42.6\%), and reaches 333 bugs, an increase of 56.3\%. Qwen3-32B resolves 90 bugs on average (18.1\%) and the cumulative union reaches 184 bugs resolved, a significant +103.3\% improvement. GPT-5-mini goes from 164, on average, to 281 bugs resolved, an improvement of +71.5\%. On average, the cumulative union of small-tier LLMs increases by 77.06\% in the 6 runs.

\begin{tcolorbox}[
                  colback=gray!5, colframe=black!60,
                  left=1pt, right=1pt, top=1pt, bottom=1pt,
                  title={\textbf{Key finding}}]
All 9 LLMs show consistent complementarity, where each additional run contributes new bug fixes, although this phenomenon is much more significant in mid-tier and small-tier LLMs. 
The improvement of the cumulative union w.r.t. the mean run is 25.75\% for large-tier LLMs, 73.71\% for mid-tier LLMs, and 77.06\% for small-tier LLMs.
\end{tcolorbox}

\subsection{RQ2: Convergence and Correctness}
\label{sec:rq2}
We address this question in two parts. First, we examine whether a single LLM producing the same patch across independent runs (within-model convergence) can serve as a signal for correctness. Second, we examine whether two different LLMs producing equivalent patches (cross-model agreement) correlates with correctness. \textbf{Figure~\ref{fig:convergence}} shows the correctness ratio and bug count at each convergence level $N$ for all 9 LLMs, for both semantic and syntactic convergence. For each convergence level, we report the number of bugs where exactly $N$ out of 6 runs produce equivalent patches and the fraction of those that are correctly resolved.

\begin{enumerate}
    \item[1)] \textbf{Within-model convergence:}
\end{enumerate}

\textbf{Semantic convergence} occurs frequently across all LLMs, where even at $N = 2/6$ most LLMs show convergence in over 480 bugs. At full convergence ($N = 6/6$), large-tier LLMs achieve the highest correctness ratio, averaging 69.6\% (on average 214 correctly patched out of the 302 converged bugs per LLM). Among the mid-tier LLMs the correctness ratio averages 44.0\% (52/120 converged bugs per LLM), and among the small-tier LLMs it averages 42.3\% (34/81 converged bugs per LLM). On average, the correctness ratio at $N = 6/6$ exceeds the single-run resolve rate in every tier, confirming that full semantic convergence provides a stronger correctness signal than any individual run. We illustrate this in \textbf{Example~\ref{ex:claude-syn-nonconvergent-correct}}, where syntactically different patches across runs all correctly resolve the bug.

\textbf{Syntactic convergence} is less frequent than semantic convergence, but all 9 LLMs show syntactic convergence at $N = 2/6$ with varying correctness ratios. Among the large-tier LLMs, the correctness ratio averages 69.2\% (on average 300 correctly patched out of the 439 converged bugs per LLM). Among the mid-tier LLMs it averages 72.0\% (52/73 converged bugs per LLM), and among the small-tier LLMs it averages 58.4\% (92/189 converged bugs per LLM). At higher convergence levels, the number of LLMs with syntactic convergence progressively decreases from eight at $N = 3/6$ to six at $N = 5/6$, as GPT-4o, Claude-Sonnet-3.5, and GPT-5 successively lose convergence, while the correctness ratio generally improves for the remaining LLMs.

At full convergence ($N = 6/6$), four LLMs produce syntactically identical patches across all 6 runs. The large-tier LLMs achieve a correctness ratio of 86.0\% (117 correctly patched out of the total 136 converged bugs), the mid-tier LLMs achieve 100.0\% (1/1 converged bugs), and the small-tier LLMs achieve 66.7\% (2/3 converged bugs). We illustrate syntactic convergence with a concrete example in \textbf{Example~\ref{ex:claude-syn-correct}}.

\begin{tcolorbox}[
                  colback=gray!5, colframe=black!60,
                  left=1pt, right=1pt, top=1pt, bottom=1pt,
                  title={\textbf{Key finding}}]
Within-model convergence correlates with correctness across all 9 LLMs. Semantic convergence at $N = 6/6$ yields correctness ratios from 32.3\% (Qwen3-32B) to 76.3\% (Claude-Opus-4.7), consistently exceeding single-run resolve rates. With syntactic convergence at $N = 6/6$, LLMs achieve high correctness ratios, ranging from 50.0\% (Qwen3-32B) to 100.0\% (Devstral-2-123B, Kimi-K2-Instruct).
\end{tcolorbox}

\begin{enumerate}
    \item[2)] \textbf{Cross-model agreement:}
\end{enumerate}

\begin{figure*}[t]
    \centering
    \includegraphics[width=\textwidth]{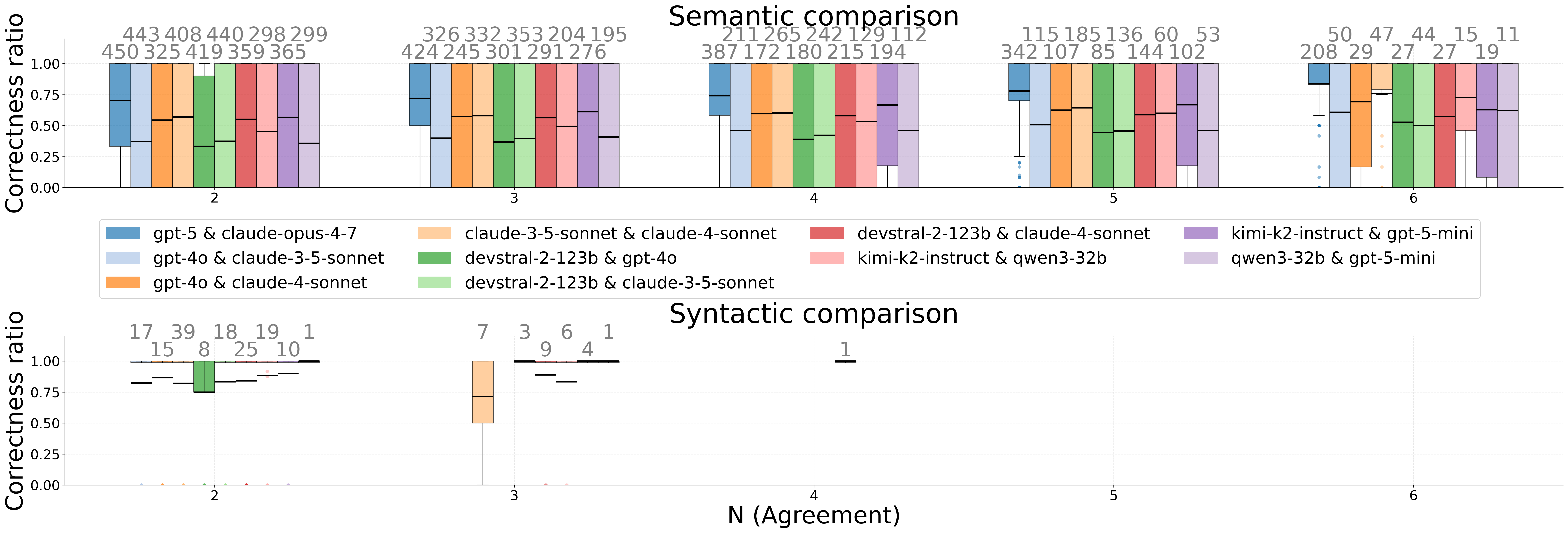}
    \vspace{-2em}
    \caption{Cross-model semantic and syntactic convergence across 6 runs for all 10 within-tier pairs. Converged bug count is represented above each bar in grey.}
    \label{fig:crossmodel}
    \vspace{-1.1em}
\end{figure*}

\textbf{Figure~\ref{fig:crossmodel}} shows semantic and syntactic cross-model convergence for the 10 within-tier pairs. Semantic cross-model agreement occurs across all 10 pairs. At full agreement ($N = 6/6$), the large-tier pair GPT-5 and Claude-Opus-4.7 achieves a correctness ratio of 83.6\% (174 correctly patched out of the total 208 converged bugs). Among the mid-tier pairs, the correctness ratio averages 61.1\% (on average 23 correctly patched out of the 37 converged bugs per pair), and among the small-tier pairs it averages 65.9\% (10/15 converged bugs per pair). Syntactic cross-model convergence occurs in 9 out of 10 pairs at $N = 2/6$ with high correctness ratios averaging 82.2\% (17/20 converged bugs per pair) for mid-tier and 92.8\% (9/10 converged bugs per pair) for small-tier pairs, but remains rare and does not reach full agreement ($N = 6/6$) for any pair.
\begin{tcolorbox}[
                  colback=gray!5, colframe=black!60,
                  left=1pt, right=1pt, top=1pt, bottom=1pt,
                  title={\textbf{Key finding}}]
Cross-model convergence also correlates with correctness across all 10 within-tier pairs. Semantic cross-model convergence at $N = 6/6$ yields correctness ratios from 50.0\% (Devstral-2-123B and Claude-Sonnet-3.5) to 83.6\% (GPT-5 and Claude-Opus-4.7), consistently exceeding the correctness ratios observed for individual LLMs at lower within-model convergence levels. With syntactic cross-model convergence at $N = 2/6$, pairs achieve high correctness ratios ranging from 75.0\% to 100.0\%.
\end{tcolorbox}

The within-model and cross-model convergence trends are statistically significant (Fisher's exact test, two-sided, with Benjamini--Hochberg correction $p_{\text{BH}} \leq 2.8 \times 10^{-4}$ for all 9 LLMs, and $p_{\text{BH}} \leq 8.6 \times 10^{-2}$ for the within-tier pairs).

\subsection{RQ3: Limits of Convergence as a Correctness Signal}

We examine the limits of convergence in two parts. First, we characterize bugs where convergence produces the same incorrect patch across all runs. Second, we analyze how convergence-correctness relationship varies across bug difficulty.

Full semantic convergence ($N = 6/6$) can still produce incorrect patches. Among the large-tier LLMs, an average of 30.4\% of converged bugs are incorrect, where GPT-5 produces incorrect converged patches for 91 out of 245 converged bugs (37.1\%) and Claude-Opus-4.7 for 85 out of 358 (23.7\%). The incorrect convergence rate is higher for mid-tier LLMs (56.0\% on average) and small-tier LLMs (57.7\% on average). On average per LLM, incomplete fixes account for 55.2\% of incorrectly converged patches, where the converged patch addresses some but not all \texttt{FAIL\_TO\_PASS} tests, consistent with the patch overfitting problem documented in automated program repair~\cite{PetkeMKAS24}. We illustrate a concrete case in \textbf{Example~\ref{ex:claude-syn-false}}, where the LLM consistently produces the same incorrect patch across all 6 runs. On average per LLM, Django accounts for 48.8\% of incorrectly converged bugs, followed by sympy (10.4\%), sphinx-doc (8.0\%), and pylint-dev (5.1\%).

\begin{tcolorbox}[
                  colback=gray!5, colframe=black!60,
                  left=1pt, right=1pt, top=1pt, bottom=1pt,
                  title={\textbf{Key finding}}]
Convergence to incorrect patches follows systematic patterns rather than random failure. Incomplete fixes account for 55.2\% of incorrectly converged patches on average per LLM, where the converged patch addresses only a subset of required tests. The rate of incorrect convergence varies by tier, from 30.4\% on average for large-tier LLMs to 56.0\% for mid-tier and 57.7\% for small-tier LLMs.
\end{tcolorbox}

\begin{table}[t]
    \centering
    \caption{Semantic convergence correctness by bug difficulty, aggregated over all (bug, LLM) pairs within each tier.}
    \vspace{-1em}
    \label{tab:rq5_semantic}
    \resizebox{\linewidth}{!}{
    \begin{tabular}{llrrr}
        \toprule
        Tier & Difficulty & \makecell[l]{Baseline\\(single-run)} & 6/6 & $n$ (6/6) \\
        \midrule
        \multirow{4}{*}{Large}
        & Easy ($<$15 min)  & 78.6\% & 82.4\% (224/272) & 272 \\
        & Medium (15m--1h)  & 59.0\% & 63.0\% (192/305) & 305 \\
        & Hard (1--4h)      & 30.0\% & 45.8\% (11/24)   &  24 \\
        & Very Hard ($>$4h) &  0.0\% &  0.0\% (0/2)     &   2 \\
        \midrule
        \multirow{4}{*}{Mid}
        & Easy ($<$15 min)  & 51.4\% & 60.7\% (147/242) & 242 \\
        & Medium (15m--1h)  & 27.1\% & 28.5\% (59/207)  & 207 \\
        & Hard (1--4h)      & 10.8\% &  8.3\% (2/24)    &  24 \\
        & Very Hard ($>$4h) &  0.0\% &  0.0\% (0/6)     &   6 \\
        \midrule
        \multirow{4}{*}{Small}
        & Easy ($<$15 min)  & 44.3\% & 55.7\% (64/115)  & 115 \\
        & Medium (15m--1h)  & 25.8\% & 32.5\% (38/117)  & 117 \\
        & Hard (1--4h)      &  6.7\% & 10.0\% (1/10)    &  10 \\
        & Very Hard ($>$4h) &  3.7\% &  0.0\% (0/2)     &   2 \\
        \bottomrule
    \end{tabular}
    }
    \vspace{-1em}
\end{table}

\begin{table}[t]
    \centering
    \caption{Syntactic convergence correctness by bug difficulty, aggregated over all (bug, LLM) pairs within each tier.}
    \vspace{-1em}
    \label{tab:rq5_syntactic}
    \resizebox{\linewidth}{!}{
    \begin{tabular}{llrrr}
        \toprule
        Tier & Difficulty & \makecell[l]{Baseline\\(single-run)} & 6/6 & $n$ (6/6) \\
        \midrule
        \multirow{4}{*}{Large}
        & Easy ($<$15 min)  & 78.6\% & 91.4\% (74/81) & 81 \\
        & Medium (15m--1h)  & 59.0\% & 77.4\% (41/53) & 53 \\
        & Hard (1--4h)      & 30.0\% & 100.0\% (2/2)  &  2 \\
        & Very Hard ($>$4h) &  0.0\% &              -- &  0 \\
        \midrule
        \multirow{4}{*}{Mid}
        & Easy ($<$15 min)  & 51.4\% & 100.0\% (1/1)  &  1 \\
        & Medium (15m--1h)  & 27.1\% &              -- &  0 \\
        & Hard (1--4h)      & 10.8\% &              -- &  0 \\
        & Very Hard ($>$4h) &  0.0\% &              -- &  0 \\
        \midrule
        \multirow{4}{*}{Small}
        & Easy ($<$15 min)  & 44.3\% & 66.7\% (2/3)   &  3 \\
        & Medium (15m--1h)  & 25.8\% &              -- &  0 \\
        & Hard (1--4h)      &  6.7\% &              -- &  0 \\
        & Very Hard ($>$4h) &  3.7\% &              -- &  0 \\
        \bottomrule
    \end{tabular}
    }
    \vspace{-1em}
\end{table}

\textbf{Tables~\ref{tab:rq5_semantic} and~\ref{tab:rq5_syntactic}} show the convergence correctness by bug difficulty for each tier. Full syntactic convergence ($N = 6/6$) is rare outside the large tier, resulting in empty cells (marked with ``--'') in Table~\ref{tab:rq5_syntactic}. For semantic convergence, the correctness ratio at $N = 6/6$ consistently exceeds the single-run baseline for Easy and Medium bugs across all tiers. Among the large-tier LLMs, semantic convergence at $N = 6/6$ yields a correctness ratio of 82.4\% (224/272 converged bugs) for Easy bugs and 63.0\% (192/305) for Medium bugs, compared to single-run baselines of 78.6\% and 59.0\%, respectively. Among the mid-tier LLMs, the same pattern holds with a correctness ratio of 60.7\% (147/242) for Easy and 28.5\% (59/207) for Medium, compared to baselines of 51.4\% and 27.1\%. Among the small-tier LLMs, the correctness ratio reaches 55.7\% (64/115) for Easy and 32.5\% (38/117) for Medium, compared to baselines of 44.3\% and 25.8\%. For Hard and Very Hard bugs, convergence is rare across all tiers and sample sizes are too small for reliable analysis. Syntactic convergence at $N = 6/6$ shows a similar pattern for the large tier, with a correctness ratio of 91.4\% (74/81) for Easy and 77.4\% (41/53) for Medium bugs, but is too rare outside the large tier for per-difficulty analysis.

\begin{tcolorbox}[
                  colback=gray!5, colframe=black!60,
                  left=1pt, right=1pt, top=1pt, bottom=1pt,
                  title={\textbf{Key findings}}]
(1) Convergence is a stronger correctness signal for Easy and Medium bugs than for Hard and Very Hard bugs, where convergence is rare and sample sizes are too small for a reliable analysis.

(2) The official SWE-bench Verified difficulty labels align with the observed single-run resolve rates across all tiers, with baselines decreasing from 78.6\% for Easy to 30.0\% for Hard (large-tier), 51.4\% to 10.8\% (mid-tier), and 44.3\% to 6.7\% (small-tier), confirming that the difficulty tiers meaningfully separate bugs into groups where convergence provides different levels of correctness.
\end{tcolorbox}

\section{Examples}
\label{sec:examples}
This section presents concrete examples of patches generated by convergent and non-convergent agentic executions, illustrating both correct and incorrect outcomes.

% Claude Opus 4.7 — Syntactically Convergent, Correct
% Instance: django__django-10097
% Model: Claude Opus 4.7 | Method: Syntactic
% Convergence: Yes (6/6 syntactic)
% Correct: Yes
%
% Usage in paper: \input{examples/claude_syn_correct}

\subsection{Full Convergence, Correct}
\label{ex:claude-syn-correct}

%\textbf{Instance:} \texttt{django\_\_django-10097}

% \textbf{Model:} Claude Opus 4.7

% \textbf{Method:} Syntactic

% \textbf{Convergence:} Yes (6/6 syntactic)

% \textbf{Correct:} Yes

%\subsubsection{Description}

This bug corresponds to the \texttt{django\_\_django-10097} instance in SWE-bench. 
All 6 runs of Claude Opus 4.7 produce the exact same patch (syntactic/semantic convergence at 6/6). The patch correctly fixes a URL validation bug in Django where the \texttt{URLValidator} did not handle the case when the \texttt{schemes} parameter is \texttt{None}. The fix provides a default value of \texttt{['http', 'https', 'ftp', 'ftps']} when \texttt{schemes} is not specified.

This example demonstrates that convergence is a strong correctness signal: when Claude Opus 4.7 produces the same patch across all 6 independent runs, the patch is likely correct. The model consistently arrives at the same solution, indicating high confidence in the fix.

%\subsubsection{Patch}
% \vspace{0.75em}
\begin{lstlisting}[language=Python]
diff --git a/django/core/validators.py b/django/core/validators.py
index 92394a7..c1c9cd1 100644
--- a/django/core/validators.py
+++ b/django/core/validators.py
@@ -94,7 +94,7 @@
-    schemes = ['http', 'https', 'ftp', 'ftps']
+    schemes = schemes if schemes is not None else ['http', 'https', 'ftp', 'ftps']
\end{lstlisting}
% \vspace{0.75em}
%\subsubsection{Outcome}

%resolved=True in all 6 runs. Convergence bucket: 6/6 syntactic.

%\subsubsection{Why This Matters}

 % - Claude syntactic 6/6, correct (convergence, and correct patch)
\vspace{-1em}
%\input{examples/claude_sem_correct.tex} % - Claude semantic 6/6, correct (convergence, and correct patch)
%\input{examples/gpt_syn_correct.tex} % - GPT-5 mini syntactic 6/6, correct (convergence, and correct patch)
%\input{examples/gpt_sem_correct.tex} % - GPT-5 mini semantic 6/6, correct (convergence, and correct patch)
%\input{examples/cross_sem_correct.tex} % - Cross-model semantic 6/6, correct (convergence, and correct patch)

% Claude Opus 4.7 — Syntactically Non-Convergent, Correct
% Instance: django__django-11149
% Model: Claude Opus 4.7 | Method: Syntactic
% Convergence: No (1/6 syntactic)
% Correct: Yes
%
% Usage in paper: \input{examples/claude_syn_nonconvergent_correct}

\subsection{Syntactic Non-Convergence, Correct}
\label{ex:claude-syn-nonconvergent-correct}

% \textbf{Instance:} \texttt{django\_\_django-11149}

% \textbf{Model:} Claude Opus 4.7

% \textbf{Method:} Syntactic

% \textbf{Convergence:} No (1/6 syntactic)

% \textbf{Correct:} Yes

%\subsubsection{Description}
This bug corresponds to the \texttt{django\_django-11149} instance in SWE-bench. 
Claude produces different patches across runs (no syntactic convergence), but all patches resolve the bug correctly. The model finds different valid solutions, i.e., different ways to fix the admin options issue. Only 1 out of 6 runs agrees with the reference patch, yet all 6 runs produce patches that pass the test suite.

%\subsubsection{Patch}
% \vspace{0.75em}
\begin{lstlisting}[language=Python]
# Run 1 (reference patch):
diff --git a/django/contrib/admin/options.py b/django/contrib/admin/options.py
index 880a2cc..00c73e7 100644
--- a/django/contrib/admin/options.py
+++ b/django/contrib/admin/options.py
@@ -2111,31 +21 @@
-    def formfield_for_foreignkey(self, db_field, request, **kwargs):
-        ...
+    def formfield_for_foreignkey(self, db_field, request, **kwargs):
+        db = kwargs.pop('using', None)
+        if db:
+            kwargs['using'] = db
+        return super().formfield_for_foreignkey(db_field, request, **kwargs)
# Run 2 (different approach, same correctness):
diff --git a/django/contrib/admin/options.py b/django/contrib/admin/options.py
+    def formfield_for_foreignkey(self, db_field, request, **kwargs):
+        if 'using' in kwargs:
+            db = kwargs.pop('using')
+            return super().formfield_for_foreignkey(db_field, request, using=db, **kwargs)
+        return super().formfield_for_foreignkey(db_field, request, **kwargs)
# Runs 3-6: other syntactic variations, all correct
\end{lstlisting}
% \vspace{0.75em}
% \subsubsection{Outcome}

% resolved=True in all 6 runs. Convergence bucket: 1/6 syntactic. Different code, same correctness.

% \subsubsection{Why This Matters}

This example demonstrates that syntactic non-convergence does not imply incorrectness. The model can produce different patches across runs that all correctly resolve the bug. This motivates running multiple runs to increase coverage: even when the model does not converge, each run may produce a different valid fix for same bug.
 % - Claude syntactic 1/6, correct (no convergence, but correct patch)
%\input{examples/claude_sem_nonconvergent_correct.tex} % - Claude semantic 1/6, correct (no convergence, but correct patch)
%%\input{examples/gpt_syn_nonconvergent_correct.tex} % - GPT-5 mini syntactic 1/6, correct (no convergence, but correct patch)
%\input{examples/gpt_sem_nonconvergent_correct.tex} % - GPT-5 mini semantic 1/6, correct (no convergence, but correct patch)
%\input{examples/cross_sem_nonconvergent_correct.tex} % - Cross-model semantic 2/6, correct (no convergence, but correct patch)

% Claude Opus 4.7 — Convergence to an Incorrect Patch (Syntactic, Incorrect)
% Instance: django__django-10999
% Model: Claude Opus 4.7 | Method: Syntactic
% Convergence: Yes (6/6 syntactic)
% Correct: No
%
% Usage in paper: \input{examples/claude_syn_false}

\subsection{Full Syntactic Convergence, Incorrect}
\label{ex:claude-syn-false}

% \textbf{Instance:} \texttt{django\_\_django-10999}

% \textbf{Model:} Claude Opus 4.7

% \textbf{Method:} Syntactic

% \textbf{Convergence:} Yes (6/6 syntactic)

% \textbf{Correct:} No

% \subsubsection{Description}
This bug corresponds to the \texttt{django\_django-10999} instance in SWE-bench.
All 6 runs produce the exact same patch (syntactic convergence at 6/6), but the patch is incorrect. The regex change for duration parsing in \texttt{dateparse.py} introduces a bug: the lookahead \texttt{(?=\textbackslash d+:\textbackslash d+)} is replaced with \texttt{(?=-?\textbackslash d+:-?\textbackslash d+)}, which changes the matching behavior. The original regex required the hours to be followed by \texttt{dd:dd} (two digits colon two digits), but the patched version allows negative signs, causing it to match invalid duration strings.

This is a case of \textbf{convergence to an incorrect patch}, where the LLM consistently produces the same incorrect patch. The convergence signal (6/6 syntactic agreement) would mislead a practitioner into trusting this patch.

%\subsubsection{Patch}
% \vspace{0.5em}
\begin{lstlisting}[language=Python]
diff --git a/django/utils/dateparse.py b/django/utils/dateparse.py
index 8d08b7d..a037758 100644
--- a/django/utils/dateparse.py
+++ b/django/utils/dateparse.py
@@ -29,7 +29,7 @@
 standard_duration_re = re.compile(
     r'(?:(?P<days>-?\d+) (days?, )?)?'
-    r'((?:(?P<hours>-?\d+):)(?=\d+:\d+))?'
+    r'((?:(?P<hours>-?\d+):)(?=-?\d+:-?\d+))?'
     r'(?:(?P<minutes>-?\d+):)?'
     r'(?P<seconds>-?\d+)'
     r'(?:\.(?P<microseconds>\d{1,6})\d{0,6})?'
\end{lstlisting}
% \vspace{0.5em}
% \subsubsection{Outcome}

% resolved=False in all 6 runs. Convergence bucket: 6/6 syntactic. The model consistently converges on the same incorrect patch.

% \subsubsection{Why This Matters}

This example demonstrates the limits of convergence as a correctness signal. Even when the model produces the same patch across all 6 runs (full syntactic convergence), the patch can be incorrect. This is convergence to an incorrect patch, i.e., the LLM is consistently wrong. In our study, 14.0\% of fully converged bugs for Claude Opus 4.7 (19/136 syntactic, 85/358 semantic) show this pattern. Practitioners should treat convergence as a strong but not infallible signal, and supplement it with test execution and manual review.
 % - Claude syntactic 6/6, incorrect (converged but incorrect patch)
%\input{examples/claude_sem_false.tex} % - Claude semantic 6/6, incorrect (converged but incorrect patch)
%\input{examples/flaky_test_matplotlib.tex} % - flaky test
%\input{examples/flaky_test_requests.tex} % - flaky test

\section{Threats to Validity}
\label{sec:threats}

\textbf{Construct validity.} Our correctness measures rely on test outcomes. The original SWE-bench test suites may be non-exhaustive, so a resolved instance may not be fully correct, and semantically equivalent patches may differ on untested behavior. We employ the augmented test suites of SWE-ABS to mitigate this, however they may still be non-exhaustive.

\textbf{Internal validity.} The observed convergence-correctness relationship may be affected by confounding factors such as bug difficulty, benchmark-specific effects, and stochastic settings. Easier bugs are more likely to both converge and be solved correctly, potentially inflating the correlation. Although our per-difficulty analysis across all three capability tiers shows that convergence consistently exceeds single-run baselines for Easy and Medium bugs, the threat cannot be fully eliminated. Moreover, different sampling parameters, model temperature, or prompting strategies could alter convergence behavior and correctness outcomes.

\textbf{External validity.} We evaluate nine LLMs spanning three capability tiers on a single benchmark. While the convergence-correctness correlation holds across all tiers for semantic convergence, syntactic convergence at $N = 6/6$ is rare outside the large tier, suggesting that convergence behavior varies with model capability. Our findings may not generalize to other agent frameworks, benchmarks, or programming languages.

\section{Conclusion}

We present an empirical evaluation on SWE-bench Verified to study whether multiple LLMs agreement signals patch correctness. Our key findings are:

\begin{itemize}[leftmargin=*]
    \item Multiple runs of the same LLM are complementary. The cumulative union of resolved bugs increases by 25.75\% for large-tier, 73.71\% for mid-tier, and 77.06\% for small-tier LLMs in comparison to a mean single run. This suggests that ensemble strategies might be beneficial in cases in which weaker LLMs are employed. 
    
    \item Convergence correlates with correctness both within and across LLMs. For within-model semantic convergence at $N = 6/6$, the correctness ratio averages 69.6\% for large-tier, 44.0\% for mid-tier, and 42.3\% for small-tier LLMs, compared to single-run resolve rates of 63.7\%, 34.9\%, and 31.2\%, respectively. For within-model syntactic convergence at $N = 6/6$, the correctness ratio ranges from 50.0\% to 100.0\%. For cross-model semantic agreement at $N = 6/6$, the correctness ratio reaches 83.6\% for the large-tier pair, and ranges from 50.0\% to 76.1\% for mid-tier and from 62.1\% to 72.8\% for small-tier pairs.
    \item Convergence does not guarantee correctness. Full semantic convergence can still produce incorrect patches, where on average 30.4\% of converged bugs are incorrect for large-tier LLMs, 56.0\% for mid-tier, and 57.7\% for small-tier LLMs. Incomplete fixes account for 55.2\% of incorrect converged bugs on average per LLM. Convergence, as a signal for correctness, is strongest for Easy and Medium difficulty bugs.
\end{itemize}

These findings have practical implications for how practitioners deploy LLM-based SE agents. Convergence provides a correctness indicator that can complement test-based verification, with its strength as a signal correlating with LLM capability. Convergence is most effective when used in conjunction with test execution, particularly for small patches where incomplete fixes dominate the failure modes.

\textbf{Future work} includes (a) convergence as a feature in a learned correctness predictor, combined with static code features and test outcomes, (b) evaluation of convergence signals on agentic workflows beyond patch generation, such as test generation and issue prioritization, and (c) extending the study to additional benchmarks and programming languages.

% \newpage
\balance

\bibliographystyle{IEEEtran}
\bibliography{references}

\end{document}